# Evolution of Bennu from a closed aqueous-multiphase system: A thermochemical model of carbonaceous parent-asteroid chemistry

V.R. Manga[1,2], M.K. Kontogiannis[1], M.C. Benner[1], L.M. Chaves[1], B.S. Prince[1], N. Kerrison[1], P. Haenecour[1], S.A. Eckley[3], A.J. Ryan[1], Z. Gainsforth[4], A. J. King[5], N.V. Almeida[5], P-M. Zanetta[6], J.A. Nuth[7], L.P. Keller[3], D. Hogan[8], D. Loy[1], R. Maier[8], S.S. Russell[5], T.J. Zega[1,2]

[1]Lunar and Planetary Laboratory, University of Arizona, Tucson, AZ, USA, [2]Department of Materials Science and Engineering, University of Arizona, Tucson, AZ, USA, [3]Amentum, JETS2, Johnson Space Center, NASA, Houston, TX, USA, [4]Space Sciences Laboratory, University of California, Berkeley, CA, USA, [5]Planetary Materials Group, Natural History Museum, London, UK, [6]CNRS, Universite Jean Monnet Saint Etienne, Lyon, Frane, [7]NASA Goddard Space Flight Center, Greenbelt, MD, USA, [7]Astromaterials Research and Exploration Science Division, Johnson Space Center, NASA, Houston, TX, USA, [8]Environmental Sciences, University of Arizona, Tucson, AZ, USA. (manga@arizona.edu).

Keywords: aqueous processing, asteroid Bennu, thermochemical model, immiscible multiphase fluids, primordial soup, Eh-pH diagrams, serpentinization.

**Abstract** Asteroid Bennu samples comprised of lithological domains with distinct mineralogy and composition, provide insights into aqueous processing that is unique to small bodies. A thermochemical model based on an immiscible aqueous multiphase system (AMPS) that provides a self-consistent description of the parent body processes, conditions and the reported petrology of the Bennu samples, is proposed. The model, while enabling the characterization of the asteroidal thermodynamic setting and the aqueous phenomena, predicts elemental partitioning within an AMPS, which subsequently led to the mineral assemblages reported in hummocky, angular and mottled particles. Among its predictions, a particularly notable example is the elucidation of the observed partitioning of the rare earth elements (REE) across particle types. The C-rich and C-poor immiscible aqueous-system primarily driven by $CO_2$-ice reproduces the equilibrium REE-partitioning as well as its correlation to other elements such as phosphorus. Similarly, within the closed system framework, the calculated Eh-pH diagrams of the fluids of the AMPS revealed the conditions for the precipitation of the major mineralogy of the samples. While serpentinization - evidenced by the formation of serpentine and magnetite - anchors a *reducing and alkaline* environment, the mineralization can be described to proceed from Eh(pH) -0.25 V (~8) to -0.5 V (~12). The model also predicts inhomogeneous evolution of total inorganic carbon (and total inorganic orthophosphate) across different fluid types within the AMPS, indicating a heterogeneous distribution of measured organic matter. This proof-of-AMPS model emphasizes the behavior that led to the reported complex texture and mineralogy of the returned samples in a qualitative way.

# 1.0 Introduction

The OSIRIS-REx returned samples of Bennu have been curated in a pristine condition, enabling observations of unique aqueous phenomena with thermochemical evolution that holds major importance for *origins of life* research in astrobiology [1–8]. Motivated by the need to link the processes, materials and the environmental conditions on the parent body of Bennu, we propose a novel thermochemical model.

The petrological study of the returned samples has shown evidence of extensive aqueous processing of protoliths of near CI-chondritic composition [1,2,4]. The complete loss of textural memory of the primordial material and paucity of anhydrous silicates demonstrates the intensity of the aqueous processing. A signature feature of this asteroid sample is its mesoscale fabric, which is stitched together with at least three different particle types, hummocky, angular and mottled, with distinct mineralogy and composition [1,2]. Another interesting aspect is its high carbon content, the source of which becomes crucial in the investigations of the aqueous chemistry on Bennu’s parent body [1,2,4].

The samples with such mineralogical features that are in sharp contrast to any known terrestrial samples point to novel environmental conditions and processes. A notable difference between asteroid and Earth is the extent of gravity on small bodies in addition to the regular thermodynamic potentials (e.g. temperature and pressure), that are crucial to thermochemical evolution of aqueous systems. Bulk elemental partitioning as observed between different particle types, i.e., hummocky, angular and mottled [1–3,9,10] indicate the presence of spatially separable and chemically distinct aqueous fluids. While the spatial correlations between these different particle types are not quantitatively established, a near random distribution within the three-dimensional space could be inferred. The mineralogical and organic geochemical characterization of each particle type also showed distinct distribution densities of sulfide and magnetite grains [1,2], and distribution of organic globules [4], supporting the idea of inhomogeneities in the aqueous medium. Another equally important characteristic feature of its texture are veins [1–3,9] that show-up at different length scales, the evolution of which can be interpreted within a closed system of immiscible fluids under microgravity.

In terms of the thermal landscape of the aqueous processing of Bennu on its parent body, the abundant organic matter with significant amounts of nitrogen provides preliminary evidence for probable low temperatures [4,6,7]. While it is one of the crucial goals of a thermochemical model, an *a priori* abductive inference of aqueous processing at sub-zero temperatures from the reported abundances of organic matter and from the possible location of Bennu’s parent body near the main asteroid belt, can be made. The temperature range (~20 to 30 °C) based on the evaporite mineral sequence that is reported [3] from the samples may not correspond to the parent body aqueous processing. It is important to exercise care in estimating the thermal conditions of the main and dominant phase of aqueous processing on the parent body based on extremely low-abundance mineral phases, which were reported to be the products of evaporation. Formation of these evaporites after or around the time of Bennu’s fragmentation from its parent body cannot be ruled out. Indeed, estimation of the crucial thermodynamic potential, i.e., the temperature for such multiphase system needs to be deduced from the representative chemical potential space, wherein the major mineralogy of the carbonaceous asteroids was developed.

A thermochemical model to deduce the environmental conditions and processes that are consistent with the mineralogy of the returned samples, demands thermodynamic characterization of the asteroidal chemistry within a closed or open setting. The chemically distinct particle types with unique mineralogy and phase relations, are difficult to explain with a single fluid in a closed system setting, but a multi-fluid phase system may be more successful. Hence, a model is built based on the hypothesis, which states *precipitation from an aqueous multiphase system (AMPS) with immiscible fluids that evolved temporally at sub-zero temperatures under microgravity led to the unique textures and mineralogy that is reported from the returned samples.*

A computational framework wherein thermochemical evolution of such complex aqueous systems under microgravity can be investigated, is lacking. In addition, there are practically no aqueous thermodynamic databases at temperatures below 0 °C and at any temperature for AMPS. Addressing the situation, a model has been built based on a key assumption that aqueous two-phase system with imposed chemical potential constraint will predict the reported behavior of elemental partitioning as well as the environmental conditions (e.g. redox potential, pH etc.) of aqueous precipitation from AMPS pertinent to Bennu’s parent asteroid.

## 2.0 Proof-of-AMPS model for aqueous asteroidal chemistry

Our model involves an aqueous two-phase system (ATPS) wherein two fluids – assumed to be immiscible -- in equilibrium are calculated for thermodynamics-driven elemental partitioning. Emerging from the mixture of $H_2O$ and $CO_2$-ices the two fluids vary in abundance of dissolved/incorporated $CO_2$ while the chemical potentials of all the other elements is kept equal as an equilibrium constraint (see Figure 1). The model justification for the formation of ATPS is provided below. Within the closed-system approach, the chemical potentials pertinent to solar compositions at 2:1 water-to-rock ratio are imposed for equilibrium for each element in the ATPS. In other words, the number of moles of $CO_2$ per 1000 g of $H_2O$ of each fluid is assumed while the partitioning of all the other elements is predicted (see supplementary information for the calculations details).

### Scientific basis and justification of the assumptions in the model

The ice mixtures of polar ($H_2O$) and non-polar ($CO_2$) in conjunction with a range of solutes from the precursor rocks drive the aqueous multiphase system. For example, the aqueous two-phase systems with polymer/salt combinations, wherein polymeric amines with organic and/or inorganic salt species such as $HPO_4^{-2}$, $SO_4^{-2}$, and $CO_3^{-2}$ anions, and $NH_4^{+1}$ and $(CH_3)_4N^{+1}$ in solutions of $H_2O$-$CO_2$ mixtures can be envisioned in the formation mechanism of the immiscible solutions [11].

Temperature and the ionic strengths of the solutions dictate the critical concentration of the polymer and salt components required for the onset of liquid-liquid phase separation [11].

Bennu samples have been shown to be volatile rich with abundant carbon, nitrogen and ammonia [2,4,6,7,12]. Especially, among the different organic compounds that are reported from Bennu samples, amines are potential chemical species which drive immiscibility in aqueous solutions [4,12]. Amine-based ATPS in laboratory studies are known from literature [13]. The 3-methylaminopropylamine (MAPA) and di-ethyl ethanolamine (DEEA) have been shown to induce liquid-liquid immiscibility in $H_2O$-$CO_2$ solutions at two different temperatures (40 and 80 °C) [13]. While the origins of such organic compounds, either via their synthesis on the parent body itself, starting from *ice(s) + rock* mixtures, or from cold regions of the disk is debated [4], it is important to note their role in the aqueous phenomena. The organic matter including polycyclic aromatic hydrocarbons (PAHs) gets partitioned into the immiscible fluids depending on its polarity and hydrophobicity.

In addition, the available knowledge from laboratory studies of freezing point depression of $H_2O$ due to different solute species (e.g., sulfate, phosphates, etc.) as well as their influence on the $CO_2$/C solubility in aqueous solutions [14–16] provides the scientific basis for the sub-zero temperature hypothesis, while not ruling out a complex temperature-time profile.

## 3.0 Results

The calculated ATPS with different proportions of dissolved $CO_2$ in the C-rich and C-poor aqueous fluids while depicting the elemental partitioning between the fluids, also reveals interesting correlations among the different solutes (Figure 1). Phosphorus exhibits an anti-correlation with the REE. Similarly, S, Si and Al also correlate inversely to the REE concentrations in these fluids. The partitioning behavior is examined at different concentrations of dissolved $CO_2$, i.e., at different levels of enrichment of carbon relative to C-poor fluid. REE, except Sc, become enriched in C-rich fluids as shown in the Figure 1. The trends predicted by this preliminary proof-of-concept model agree with the experimental bulk elemental analysis from lithologically different particle types [1,2]. Particularly, the measured and reported correlation of P and REE concentrations from each particle type can be explained by the predicted partitioning within the ATPS. The model at this stage is examined and adjudicated more for the partitioning behavior and the emphasis is not on a quantitative agreement between the measurements of the Bennu samples and the model predictions. Thermodynamic models of ATPS with all the included interaction parameters between various chemical species within the pertinent multicomponent fluids at sub-zero temperatures is required to make accurate quantitative predictions of the partitioning. The different fluids, which represent different particle types, further evolve in terms of elemental partitioning during precipitation via interdiffusion to maintain the equilibrium constraint of chemical potentials.

The conditions in terms of Eh and pH for the precipitation within the ATPS are anchored by the precipitation of ‘Ser + Mag’ (i.e., serpentinization). The exact pH range for the formation of the major minerals that are reported from the Bennu samples, also depends on the strength of the reduction atmosphere (i.e., Eh). The Eh-pH range for the primary minerals Ser, Mag, sulfides (Pyr and NiS) and carbonates (Cal, Dol and Mgs) to precipitate from each fluid of the model ATPS are shown in Figure 2. The pH evolution happens not at a fixed Eh and the precipitation sequence of the carbonates can shed light on the Eh-pH pathway of evolution of the fluids during precipitation in the potential space. As seen on Fig 2a and b, the lower bound of pH for serpentine is not always the same, while the upper bound as dictated by the mag phase is the same for both fluids. This could be due to the lack of continued chemical potential constraint while both liquids are separately allowed to experience precipitation in the depicted Eh-pH space. A more refined model that mimics the possible interdiffusion between the fluids, during the precipitation, via instantaneous update of the chemical potentials is underway, and this may further constrain the lower pH-bound.

There are several important differences between the Eh-pH space of precipitation of C-rich and C-poor fluids:

1. The Mgs phase is absent in the calculated mineralogy of the C-poor fluid while it is only present in a narrow pH (Eh) range, ~9.4-9.7 (-0.32 V - -0.38 V) of C-rich fluids.

2. Among the carbonates, the C-poor fluid shows a higher propensity for Cal precipitation in contrast to the C-rich fluid, which indicates precipitation of comparable proportions of Cal and Dol within the anchored space of serpentinization.

3. The MPC ($Mg_3(PO_4)_2$) phase is only found to precipitate in a narrow pH range at ~8.

4. *Fluid-specific pH-ranges for the precipitation of Cal and Dol* are predicted from the calculation of the ATPS. Cal occurs over the pH-range, 8.1-11.2 and 10.2-12 in C-poor and C-rich fluids, respectively at Eh=-0.5 V. In the case of Dol, its narrow field of stability in the C-poor fluids gets extended to more alkaline and reducing conditions in the C-rich fluids. Cal and Dol can occur in a very narrow range of pH at ~10.8 in C-rich fluids only.

With serpentinization setting up the reducing potential via the generation of $H_2$(aq) (e.g., Olivine + $H_2O$ → Ser + Mag +$H_2$ (aq)) the Eh evolves from ~-0.25 V to more reducing conditions, -0.5 V. With such a progression in the Eh, the pH of the ATPS will evolve from 8 to 12 (see fig. 2). Such an Eh-PH pathway for the precipitation reveals a precipitation sequence, wherein Ser and Mag precipitate over the broad range of pH (Eh) 8-12 (-0.25 to -0.5 V) with sulfides, Pyr and NiS also occurring simultaneously. Among the carbonates, according to such an Eh-pH evolution pathway of fluids experiencing serpentinization, the Mg-bearing precipitates precede the formation of Cal with the latter occurring under relatively more reducing and alkaline conditions (Fig. 2). Clearly the phosphate in this ATPS model precipitates only in the initial stages of the sequence, as confined by the Eh-pH space of serpentinization. The narrow stability space of $Mg_3(PO_4)_2$ shifts to more reducing conditions in the C-rich fluid in comparison to the C-poor-fluid.

The fluids’ speciation also evolves as the ATPS experiences precipitation within the Eh-pH space as constrained by the Ser + Mag. The total inorganic carbon (TIC) and the total inorganic orthophosphate (TIP) within each fluid in the marked Eh-pH space (of Figure 2) can shed light on the conditions for abiotic synthesis of organic carbon and its further evolution in conjunction with dissolved N- and P-bearing species. The TIC (as given by the sum, $[HCO_3^{-2}]+[CO_3^{-2}]+[CO_2]$) in both fluids of the model-ATPS is negligible at pH < 10 and at all the selected reduction potentials (Figure 3a and 3b). Interestingly, the TIC of C-rich fluids is ~300 times that of the C-poor fluids, with a nearly Eh-independent abundance within the pH range, 11 to 12. Abiotically possible organic carbon would likely be synthesized in the high alkalinity (pH=10.5 to 12) region with Eh < -0.35 V.

The abundance of TIP (as given by $[HPO_4^{-2}]+[H_2PO_4^{-1}]+[H_3PO_4]+[PO_4^{-3}]$) in each fluid of the ATPS and its correlation to TIC is crucial to understand the possible reactivity between those dissolved species and to understand the phosphorylation in the context of serpentinization. The TIP is also fractionated between the C-rich and C-poor aqueous fluids with the latter fluid showing a ~1.5 times enrichment. The TIC and TIP abundances in ATPS fluids show an inverse correlation while their exact concentrations for the abiotic synthesis of organic carbon and its further phosphorylation will be calculated in the next version of the model. Nevertheless, the TIP abundance in the calculated Eh range reveals that the phosphate species are negligible at pH < 9 and indicate high alkaline fluids for phosphorylation.

## 4.0 Discussion

Aqueous fluids can spontaneously develop inside asteroidal parent bodies that are situated near and beyond the asteroid belt at temperatures as low as -70 to -100 °C. With mixtures of ices (mainly $H_2O$, $CO_2$ and $NH_3$) and dust particles of chondritic compositions, a continuous liquidus surface within the composition space of the multicomponent system cannot be ruled out[17]. A main limitation in the studies of aqueous asteroidal chemistry is a near complete lack of thermochemical and phase diagram data at sub-zero temperatures, especially at –70 ± 30 °C. The invariant reactions involving $H_2O$, $CO_2$ and $NH_3$-ices as well as the chondritic dust, mainly the deep eutectics have been speculated, but are unknown. The freezing point depression of $H_2O$ due to various salts (e.g., $SO_4^{-2}$, $PO_4^{-3}$ etc.) by a few 10s of K is known [14–16,18] and the quantification of solubility of $CO_2$ and $NH_3$ in such ensued fluid(s) are crucial for studying the thermochemical evolution of material system of interest in cosmochemistry/astrobiology. Similarly, at further lower temperatures (e.g., -70 to -100 °C), where $CO_2$-rich and $NH_3$-rich fluids can also develop, immiscible fluids on the liquidus landscape are a strong possibility. In such a scenario, the word “aqueous” might be a misnomer for other fluid(s) wherein water is not the solvent.

The ATPS model based on such an immiscible fluid landscape can lead to the observed particle types, hummocky, angular and mottled, and the range of morphologies seen in Bennu. Especially in the context of asteroidal parent bodies, wherein microgravity environments could facilitate a three-dimensional network of immiscible fluids, a petrological model representing the texture of Bennu samples can be envisioned based on the ATPS. A computational modeling framework of AMPS under microgravity, which is currently missing, is crucial to the studies of aqueous chemistry on small bodies.

Within the presented ATPS model C-rich fluids can lead to the hummocky type particles with C-poor fluids leading to the angular (or mottled particles). In addition, the fluids with different C-concentrations (i.e., TIC) while predicting elemental fractionation that is representative of different particle types also point to the possible differences in texture. The relatively high abundance of organic matter (i.e., the carbon-bearing material) in the hummocky particles also points to their origins from a C-rich fluid. In contrast, the angular particles with elemental partitioning behavior similar to C-poor, i.e., nominal aqueous fluids, could have originated from the ATPS alongside the hummocky particles.

Within ATPS, as it undergoes precipitation/mineralization, evolution of the composition of the fluids may lead to disappearance of the miscibility. Such a transition in the liquid phase can be imprinted on the developing texture of the mineral assemblages. In other words, all three particle types occurring from an ATPS cannot be ruled out. However, the current proof-of-AMPS model does not aim to reproduce the complex texture and the entire mineralogy but attempts to present a closed-system equilibrium model that could qualitatively describe the phenomena.

The P-partitioning between the C-rich and C-poor fluids sheds light on a possible enrichment mechanism towards the formation of “primordial soups” containing elements of life on small bodies. The extent of depletion of P from C-rich fluid (representing hummocky) and its corresponding enrichment in C-poor fluid, within the ATPS, depends on the relative proportions of the fluids at equilibrium. Hummocky being the predominant particle type, small quantities of P-depletion from it would lead to high P-enrichments in the minority mottled/angular particles. In other words, starting from the early precursors of ices and rocks of solar elemental abundances, wherein phosphorous is a dilute element, primordial soups with enriched CNOPS can spontaneously develop within a thermodynamic closed system.

Several missing aspects of the AMPS will be included in its next version to mature this preliminary predictive model towards a more accurate quantitative description of the mineralogy of all the lithological variations observed in Bennu. In particular, $NH_3$ is currently missing from this ATPS model and its influence on the C-rich or C-poor fluids will be included in the next version. Ultimately, it is crucial to develop a thermodynamic model of the multicomponent system, $H_2O$-$CO_2$-$NH_3$ ices with at least the major elements of the CI-chondrites (e.g. Si, Mg, Fe etc.) in the temperature range of interest ($-70 \pm 30$ °C) to accurately predict the number of immiscible fluids in the AMPS, and precipitation within such a system.

The exact concentration of carbon in the actual Bennu fluids on its parent body should not be deduced from the current ATPS model and instead it brings out the crucial role of the *immiscible thermochemistry* of the aqueous phenomena. In doing so this model also initiates a framework for the aqueous evolutions on the parent asteroid of Bennu and more generally to the aqueous asteroidal chemistry under microgravity.

## 4.1 Implications

1. The closed AMPS system with sub-zero temperatures, when defined within an asteroidal setting, shows the need for revisions of the geophysical models (e.g., mudball model for carbonaceous asteroids[19]) of the small bodies. Especially, the currently employed temperature profiles and thermal gradients in the case of small bodies may not be physically meaningful. With microgravity and reduced temperature gradients on the small asteroidal bodies, a near absence of the fluid convection in the geophysical models can be expected. Such revisions in the models will in turn facilitate accurate estimations of the duration of the aqueous processing as well as the lifetimes of those parent bodies.

2. The sub-zero temperatures of the AMPS thermochemical model also has an important implication for the investigations of the heating source in the form short-lived radionuclide inventory (e.g., $^{26}Al$) on the parent bodies. The spontaneous formation of aqueous phase within the parent bodies at temperatures as low as -70 to -100 °C facilitates re-interpretations of the initial concentration of the radionuclides. It is worth mentioning here that the sluggish kinetics of aqueous chemical reactions may not be prohibitive to the development of aqueous phases at such sub-zero temperatures.

## 5.0 Conclusions

Bennu resulted from thermochemical evolution of an aqueous system within a closed equilibrium thermodynamic setting. Interplay between an immiscible aqueous multi-phase system and microgravity at sub-zero temperatures led to the first-of-its kind texture and mineralogy that is reported from the samples. A prototype model while depicting the behavior within such an aqueous system sheds light on the elemental partitioning and Eh-pH space of precipitation from different fluids. Most importantly, the proposed aqueous model offers a novel mechanism for enrichment of the elements of life (e.g., P) towards development of “primordial soups” concentrated in bioessential elements, that could synthesize the building blocks of life under asteroidal settings. Chemical processes and environmental conditions for synthesis of amino acids and subsequent phosphorylation will be investigated under the AMPS framework in the future.

## 6.0 Materials and Methods

The calculations are performed by employing Thermo-calc software with TCAQ3 database [20] which is suitable for calculating the thermodynamic properties and Pourbaix diagrams at low PTX conditions (623 K, 3 molality and pressure up to 100 bar). In this work, a multiphase system with immiscible fluids is enforced by using chemical potential constraints. There is an extensive literature on aqueous two-phase systems. However, thermodynamic descriptions of such immiscible aqueous systems, which are of relevance to geochemistry, cosmochemistries and astrobiology are not available in literature.

The chemical potentials of solutes, $\mu_{solutes}$ within a single aqueous solution, which is based on the $H_2O$ + 1 mol $CO_2$, are calculated to input into the AMPS model. The concentrations and relative abundances of different solutes are determined based on their solar gas abundances and the water-to-rock ratio (WR). While the WR is unknown and varied within the calculations, it is also estimated/assessed based on the solar gas composition. The employed solute concentrations for the estimations of the chemical potentials are, 0.01434 m NiO, 2.514 m FeO, 3 m $SiO_2$, 0.189 m CaO, 3 m MgO, 0.000001536 m Y, 0.0000114 m Sc, 0.00000015 m La, 0.0000002785 m Nd, 0.00000039 m Ce, 0.00000013 m Dy, 0.000000032 m Eu, 0.0000000579 m Pr, 0.0000000196 m Tb with P=1 bar and T = 298 K (T is chosen arbitrarily because the database is not applicable at the desired sub-zero temperatures). The obtained $\mu_i$ of each element (see Table S-1 in supplementary information) is employed in C-poor (i.e., 1000 g of $H_2O$ with 0.01 $CO_2$) and C-rich (1000 g of $H_2O$ with 3 moles of $CO_2$) aqueous solutions. The two aqueous fluids are assumed based on the predominant $H_2O$ and $CO_2$ ices that are reported from the asteroids/comets [21]. The aqueous two-phase equilibrium is mimicked via the condition, $\mu_{i(\text{aq. fluid-1})} = \mu_{i(\text{aq. fluid-2})}$. A test of the hypothesized AMPS model demands a comprehensive aqueous thermodynamic database for a multicomponent system with at least 15 elements in the sub-zero temperature regime (300 K < T < 200 K). The proposed closed-system AMPS model reproduces the reported trends of elemental partitioning between different particle types while explaining the distinct mineralogy of each particle type. The list of mineral phases included in the calculation of the Eh-pH diagrams is shown in the supplementary information.

## Acknowledgements

This work is supported by NASA award NNH09ZDA007O and under contract NNM10AA11C of the New Frontiers program. The authors are grateful to all the OSIRIS-REx team members. The supercomputers at NASA/NAS and the HPC at the University of Arizona are acknowledged.

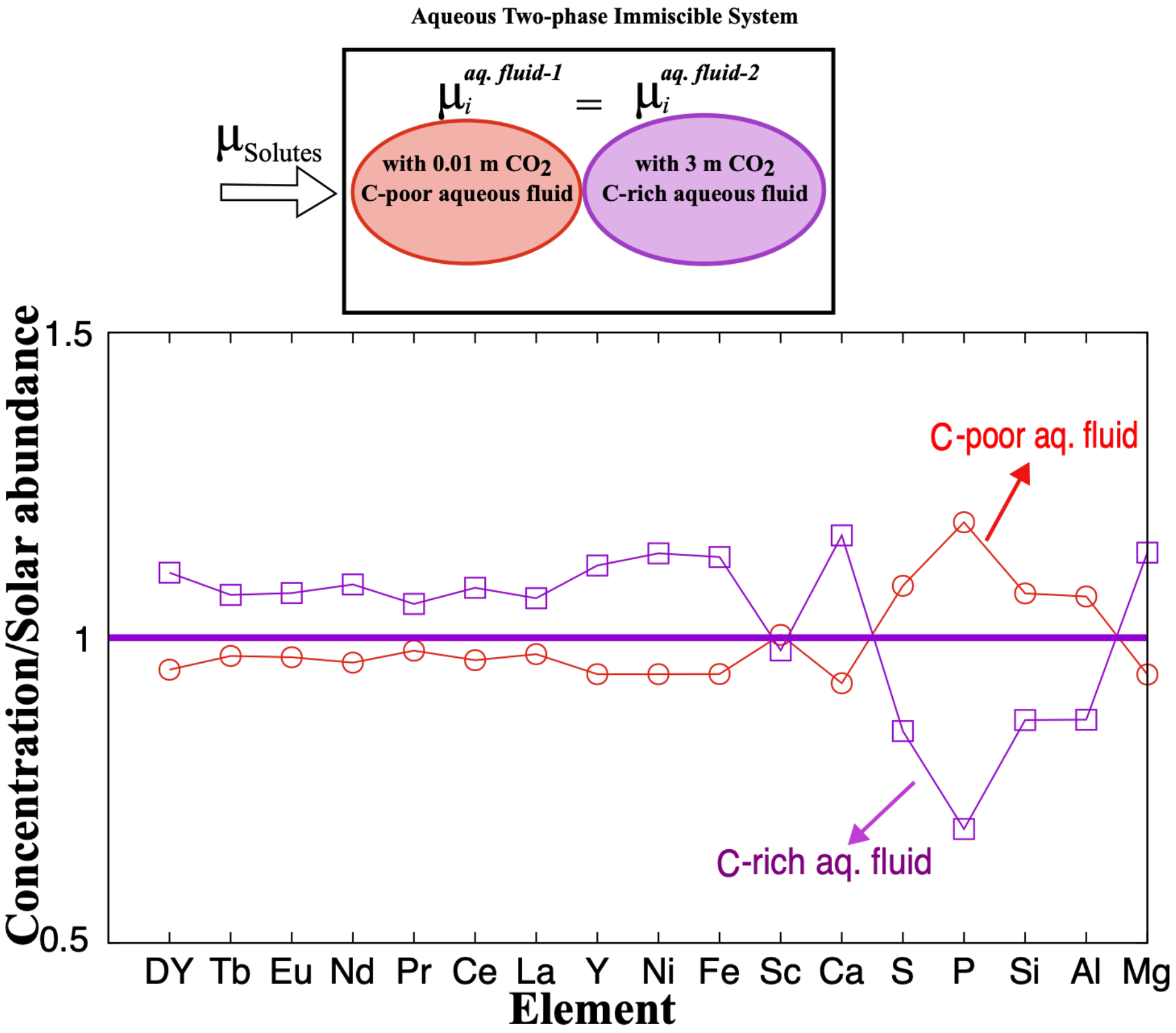

Figure 1: Calculated partitioning of various elements between the C-poor and C-rich aqueous fluids within the hypothesized AMPS model. The concentration of all the depicted elements in both the C-poor and C-rich aqueous fluids are obtained for the equilibrium condition of equality in the chemical potential.

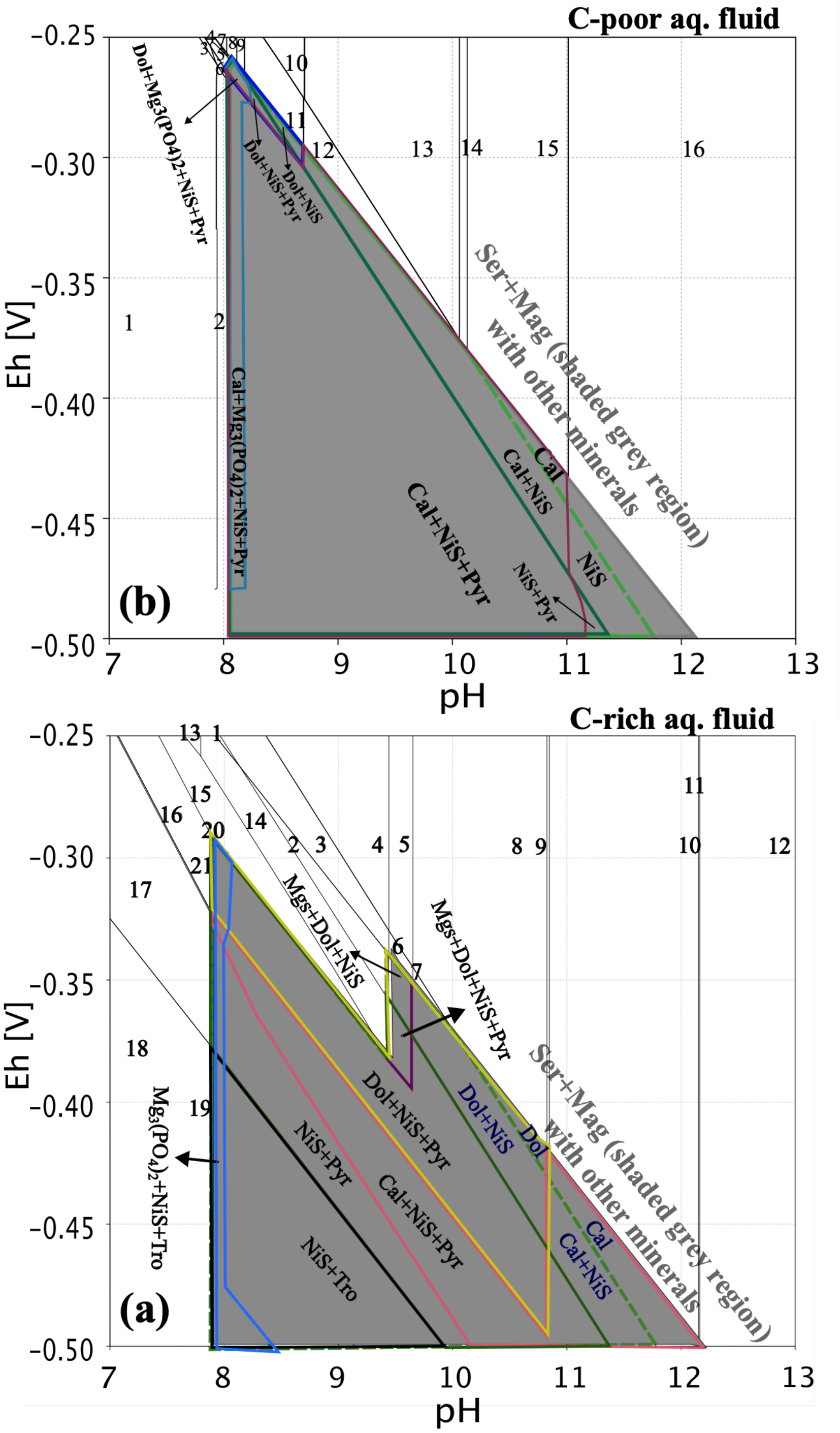

Figure 2. Calculated Eh-pH space of major minerals of the Bennu samples (the shaded area) (a) C-rich aqueous fluid (b) C-poor aqueous fluid. Cal- calcite, Ser – serpentine, Mag- magnetite, Mgs – magnesite, Dol – dolomite, Pyr – pyrrhotite, Tro - troilite. The labels of the unshaded area are given in the supplementary information. In the shaded area, the minerals that are reported from the Bennu samples are depicted as labels. A complete list of phases of different regions within the shaded area are given in the supplementary information file. The colored lines within the shaded ‘serpentine+magnetite’ area depict the regions of stability of different mineral phases.

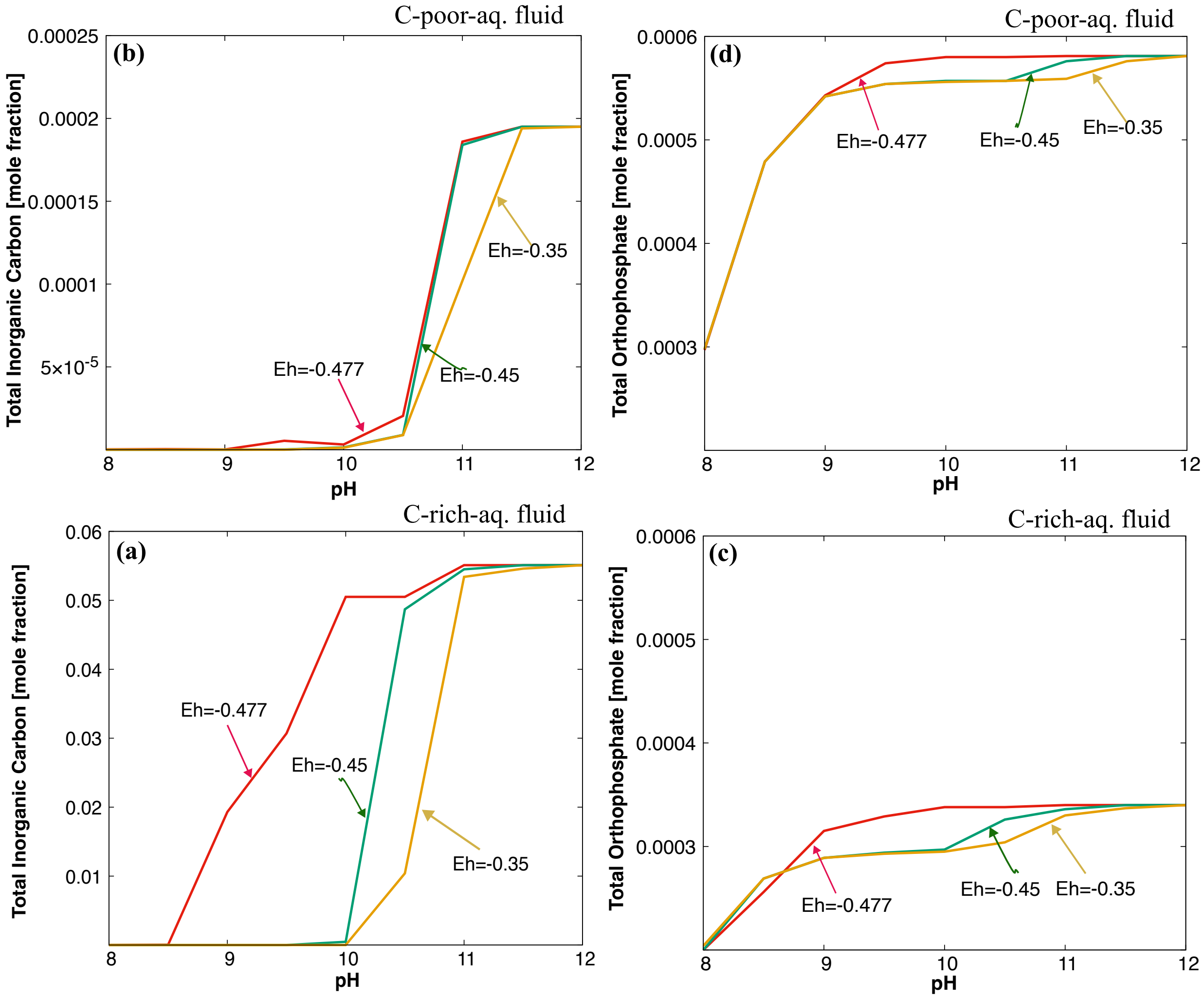

Figure 3. Calculated total inorganic carbon ($[HCO_3^{-2}]+[CO_3^{-2}]+[CO_2]$) and total inorganic orthophosphate ($[HPO_4^{-2}]+[H_2PO_4^{-1}]+[H_3PO_4]+[PO_4^{-3}]$) in the aqueous fluids at different redox potentials. (a, b) total inorganic carbon in the C-rich and C-poor aqueous fluids. (c, d) total inorganic orthophosphate in the C-rich and C-poor aqueous fluids.

## Data Availability

The required minimum data and information is provided in the supplementary file.

## Author Contributions

V.R.M: Conceptualization, Methodology, Modeling, Calculations and Writing-original draft. M.K.K, M.C.B, L.M.C, B.S.P, N.K: Data Analysis and Interpretation. P.H, S.A.E, A.J.R, Z.G, A.J.K, N.V. A, P-M. Z, J.A.N, L.P. K, D.H, D.L, R.M, S.S.R, T.J.Z: Writing-review and editing, Resources.

## Competing Interests

No competing interests

# Supplementary Information

**1.0 Aqueous-multiphase system (AMPS)** Aqueous system with stable immiscible fluids ensued by the underlying thermodynamics is referred to as aqueous-multiphase system in this work.

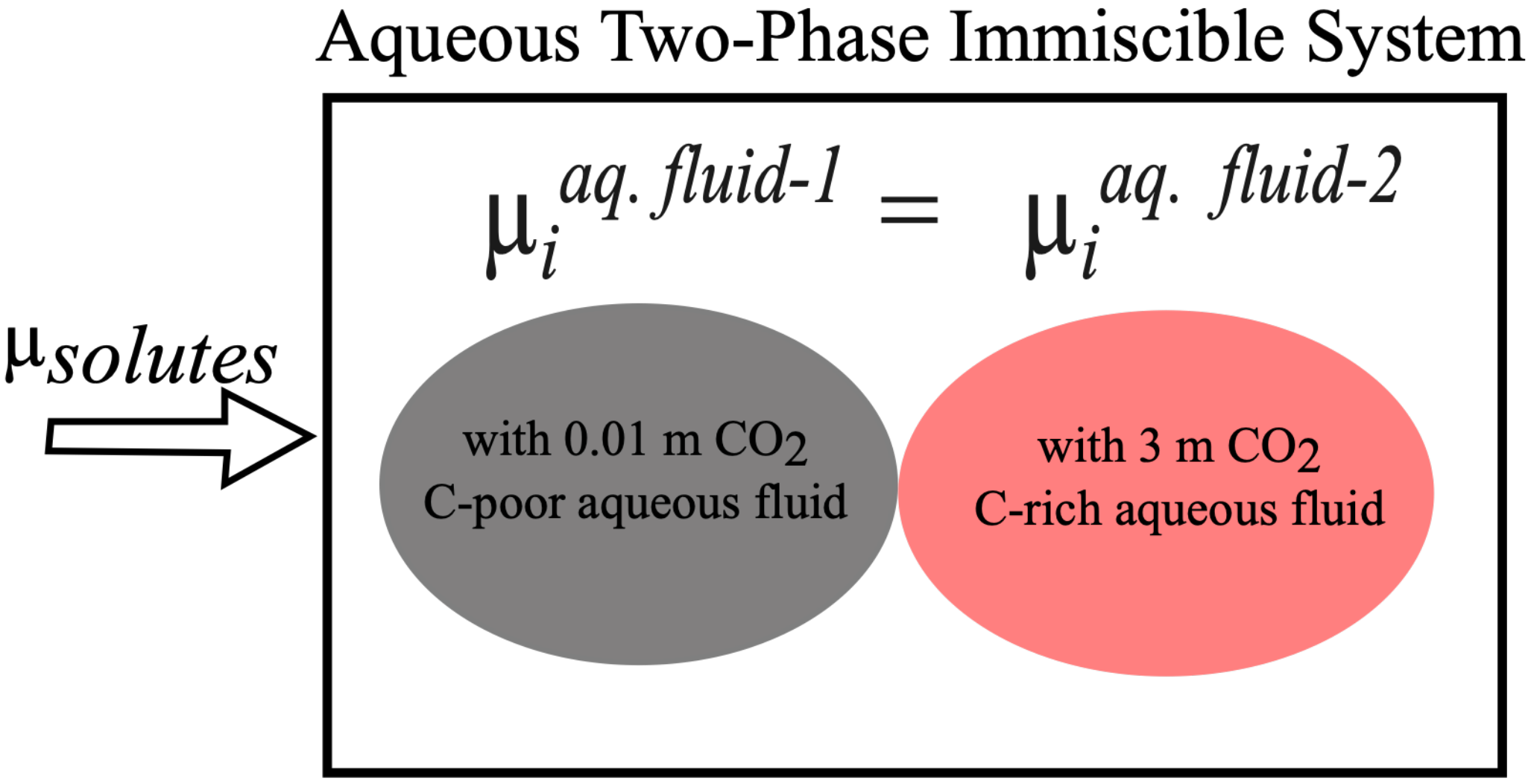

**Figure S-1**: Aqueous two-phase system with $H_2O$ and $CO_2$-ices primarily leading to the development of immiscible fluids with different proportions of dissolved elements. The relative abundance of different elements is chosen based on the solar gas composition. The water-to-rock ratio, which is an unknown, is varied in the study of equilibrium precipitation diagrams.

## 2.0 Calculations details

The $CO_2$-based immiscible solutions are an approximation which need to be tested in the sub-zero temperature regime. The elemental partitioning and Eh-pH diagrams based on such aqueous-multiphase system provides a closed-system equilibrium thermodynamic model for the aqueous processing on Bennu’s parent body and the measured mineralogy within different particle types, hummocky, angular and mottled.

Table S-1. The employed chemical potentials.

| Component | Chemical potential, $\mu$ (J/mol) |
| --- | --- |
| NiO | -256147.8 |
| FeO | -276439.61 |
| S | -10149.791 |
| P | -343630.96 |
| Al | -466020.68 |
| $SiO_2$ | -906860.26 |
| CaO | -760995.6 |
| MgO | -653024 |
| Y | -684134.53 |
| Sc | -578567.86 |
| La | -683875.23 |
| Nd | -674571.72 |
| Ce | -674257.45 |
| Dy | -671621.55 |
| Eu | -584317.09 |
| Pr | -686278.72 |
| Tb | -662118.97 |

## 2.1 List of Phases in the Eh-pH calculations:

Aqueous phase, Gas, Pyrrhotite, Serpentine, Troilite, CaO, $CaCO_3$, MgO, Magnetite, CA6H2O19SI6, Ca, Mg, Fe, Ni, Si, FeO, $SiO_2$, $MgCO_3$, $NiCO_3$, $MgC_2$, $CaFe_2O_4$, $Ca(OH)_2$, CA1H4O7SI2, CA2FE2O5, CA3H6O10SI2, FE1H2O2, FE1H3O3, FE2MG1O4, FE2NI1O4, FE2O3_GAMMA, graphite, hematite, MG2O4SI1, NiO, wustite, NiS, GAS AKERMANITE, FeCO3, SiC_BETA, $MgCa(CO_3)_2$, CaC2, Mg2C3, CA1H4O6S1, CA1O4S1, CA2H5O10_5SI3, CA3O5SI1, CA4H3O11_5SI3, CA5H11O22_5SI6, CA5H21O27_5SI6, CA5H6O20SI6, DIOPSIDE, FAYALITE, FE1H1O2, FE1O3SI1, FE1O4S1, FE2H2O4, FE2NI1O4, FE2O12S3, H1NI1O2, H2MG1O2, H2NI1O2, MERWINITE, MG1O4S1, NI1O4S1, QUARTZ, TRIDYMITE, RANKINITE, TALC, MG3(PO4)2, P2O5_ORTHORHOMBIC, P2O5_HEXAGONAL, Saponite, AL2CA1, AL2MG1O4, AL4CA1, CORUNDUM, AL12CA1O19, Sapphir, AL4CA1O7, AL2O3_DELTA, AL2O3_KAPPA, AL2CA1O4, AL1H3, AL2O3_GAMMA, AL14CA12O33, GEHLENITE, AL2CA3O6, PYROXENE, GROSSUL_, OLIVINE_G, Mullite, Al, Andalusite, Kyanite, Sillimanite, Anorthite, CORDIERITE, TREMOL_, PSEUD_WOLLAS_, ANTHOPHY_ AL4H2MG2O19SI5, DIASPORE, BOEHMITE, LAWSONI, AL2O7SI2, KAOLINITE, DICKITE, HALLOYSITE, AL2CA3H12O12, Gibbsite, BAYERITE, AL1H3O3, AL2CA4H26O20.

## 3.0 Aqueous Speciation - Bench marking the employed TCAQ3 database

Figure S-2 and S-3 show the calculated aqueous speciation of carbon and nickel, respectively, employing the TCAQ3 database (1) at 298 K. The predicted pH-range of various species of Ni and C agree well with the literature data (2, 3). For example, the calculated stability range of $CO_3^{-2}$ species in aqueous phase (Figure S-2) under alkaline conditions (pH=8-14) is in good agreement with the literature data (3).

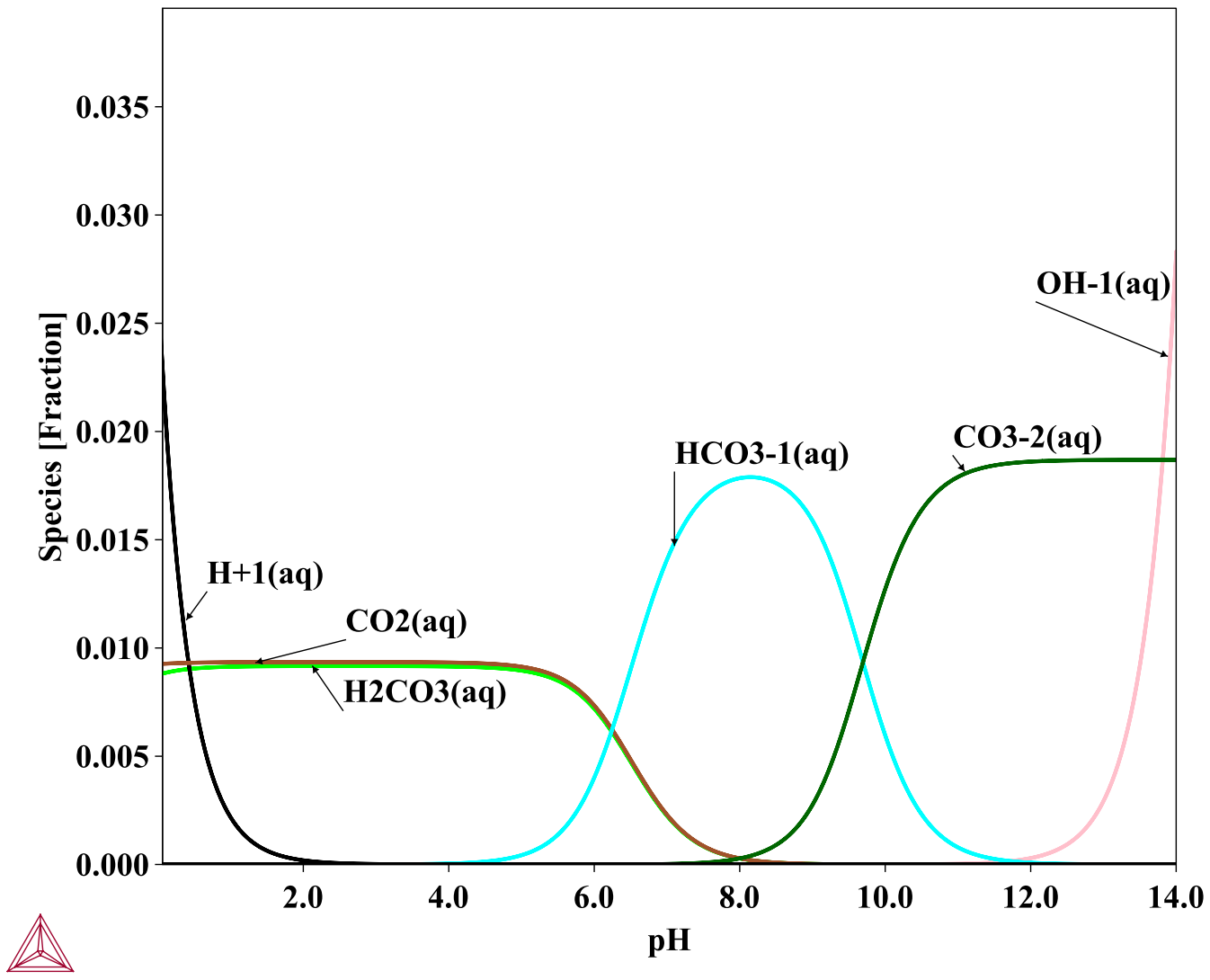

**Figure S-2:** Aqueous speciation of carbon as a function of pH predicted by using TCAQ3 database (1)

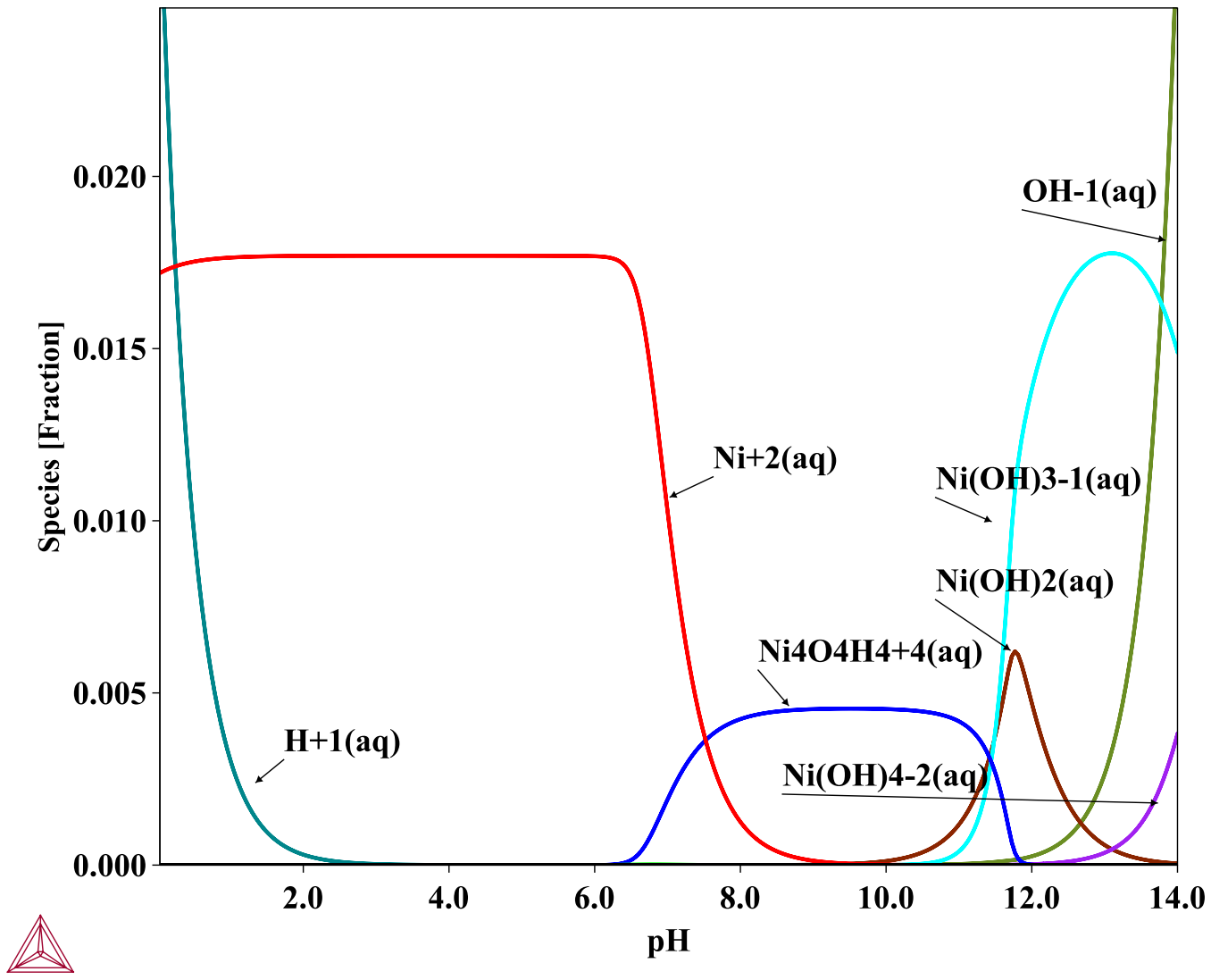

**Figure S-3:** Aqueous speciation of nickel as a function of pH predicted by using TCAQ3 database (1)

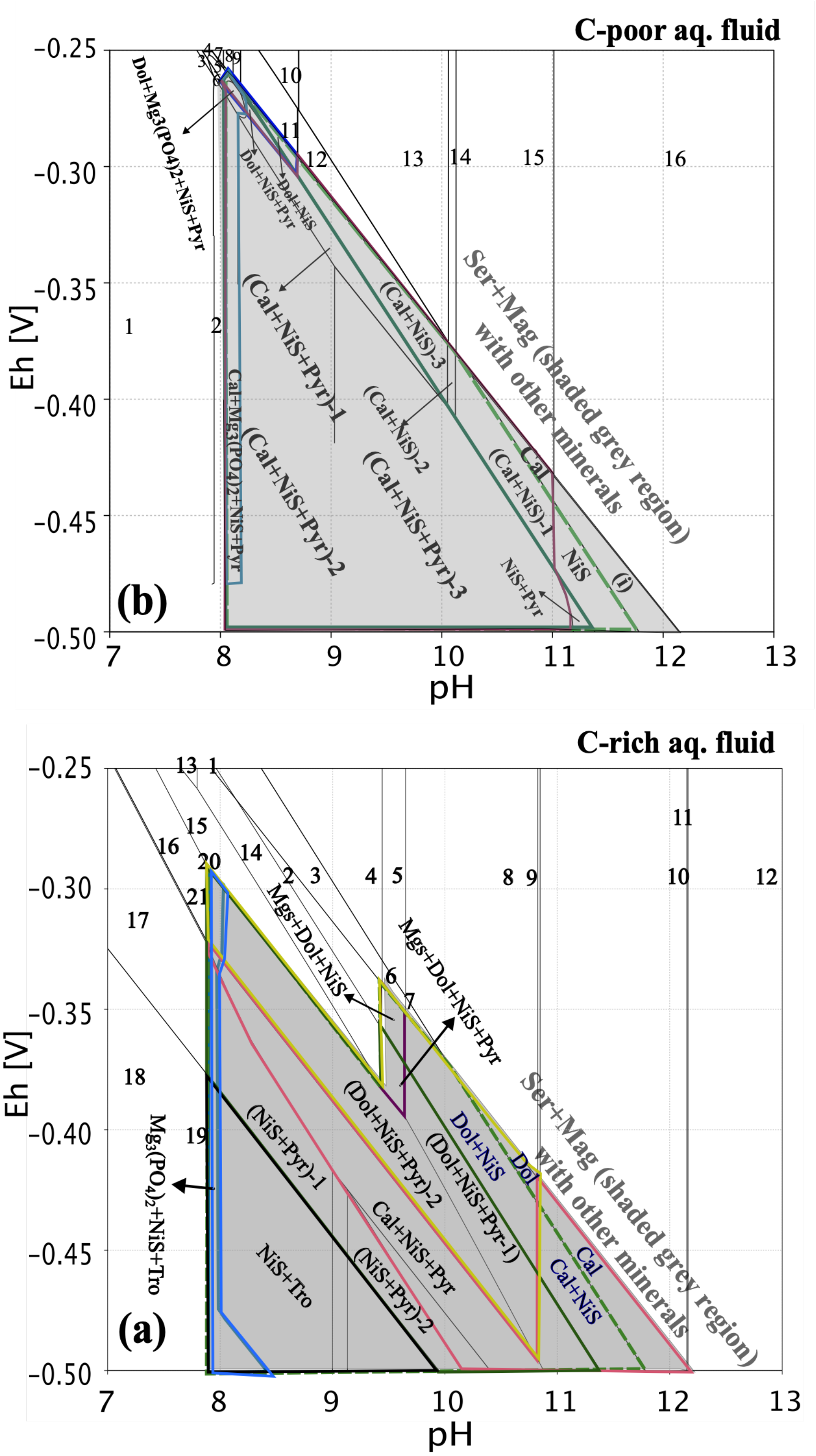

**Figure S-4:** Calculated Eh-pH space of major minerals of the Bennu samples (the shaded area). Cal- calcite, Ser – serpentine, Mag- magnetite, Mgs – magnesite, Sol – dolomite, Pyr – pyrrhotite, Tro - troilite. The labels of the unshaded and unshaded area are given below.

## Phase regions on Figure S-4(a), C-rich aqueous fluid:

1. *diaspore+talc+aqueous+$MgCO_3$+NiS+$CaMg(CO_3)_2$+hematite+pyrrhotite*
2. *diaspore+talc+aqueous+$MgCO_3$+NiS+$CaMg(CO_3)_2$+pyrrhotite*
3. *diaspore+talc+aqueous+$MgCO_3$+NiS+$CaMg(CO_3)_2$+hematite*
4. *diaspore+talc+aqueous+$MgCO_3$+ $Fe_2NiO_4$+$CaMg(CO_3)_2$+hematite*
5. *diaspore+serpentine+talc+aqueous+$MgCO_3$+ $Fe_2NiO_4$+$CaMg(CO_3)_2$+hematite*
6. *diaspore+serpentine+talc+aqueous+$MgCO_3$+NiS+$CaMg(CO_3)_2$+hematite*
7. *diaspore+serpentine+talc+aqueous+NiS+$CaMg(CO_3)_2$+hematite*
8. *diaspore+serpentine+talc+aqueous+ $Fe_2NiO_4$+$CaMg(CO_3)_2$+hematite*
9. *diaspore+serpentine+talc+aqueous+ $Fe_2NiO_4$+$CaMg(CO_3)_2$+hematite+ $CaCO_3$*
10. *diaspore+serpentine+talc+aqueous+ $Fe_2NiO_4$+hematite+ $CaCO_3$*
11. *diaspore+serpentine+talc+aqueous+ $Fe_2NiO_4$+hematite+ $CaCO_3$+tremolite*
12. *diaspore+serpentine+aqueous+ $Fe_2NiO_4$+hematite+ $CaCO_3$+tremolite*
13. *$MgCO_3$+diaspore+talc+$CaMg(CO_3)_2$+aqueous+ NiS+gas+magnetite+pyrrhotite*
14. *$MgCO_3$+diaspore+talc+$CaMg(CO_3)_2$+aqueous+ NiS+magnetite+pyrrhotite*
15. *$MgCO_3$+diaspore+talc+$CaMg(CO_3)_2$+aqueous+ NiS+graphite+magnetite+pyrrhotite*
16. *diaspore+talc+$CaMg(CO_3)_2$+aqueous+ NiS+graphite+magnetite+pyrrhotite*
17. *diaspore+talc+aqueous+NiS+magnetite+pyrrhotite*
18. *diaspore+talc+aqueous+gas+NiS+magnetite+troilite*
19. *diaspore+talc+aqueous+$Mg_3(PO_4)_2$+gas+NiS+magnetite+troilite*
20. *$MgCO_3$+diaspore+talc+$CaMg(CO_3)_2$+aqueous+$Mg_3(PO_4)_2$+NiS+magnetite+graphite+pyrrhotite*
21. *diaspore+talc+$CaMg(CO_3)_2$+aqueous+$Mg_3(PO_4)_2$+NiS+magnetite+graphite+pyrrhotite*

***Shaded area:***

**Mgs+Dol+NiS:** *$MgCO_3$+diaspore+serpentine+talc+ $CaMg(CO_3)_2$+aqueous+NiS+magnetite*

**Mgs+Dol+NiS+Pyr:** *diaspore+serpentine+talc+ $CaMg(CO_3)_2$+aqueous+NiS+magnetite+Pyrrhotite*

**Dol+NiS+Pyr:**

**(Dol+NiS+Pyr)-1:** *diaspore+serpentine+talc+ $CaMg(CO_3)_2$+aqueous+NiS+magnetite+ Pyrrhotite*

**(Dol+NiS+Pyr)-2:** *diaspore+serpentine+talc+ $CaMg(CO_3)_2$+aqueous+NiS+magnetite+graphite+Pyrrhotite*

**Cal+NiS+Pyr:** *diaspore+serpentine+talc+aqueous+NiS+magnetite+$CaCO_3$+Pyrrhotite*

**Cal+NiS:** *diaspore+serpentine+talc+aqueous+NiS+magnetite+$CaCO_3$*

**Cal:** *diaspore+serpentine+talc+aqueous+magnetite+$CaCO_3$+$Fe_2NiO_4$*

**Dol:** *diaspore+serpentine+talc+$CaMg(CO_3)_2$+aqueous+magnetite+$Fe_2NiO_4$*

**NiS+Pyr:**

**(NiS+Pyr)-1:** *diaspore+serpentine+talc+gas+aqueous+NiS+magnetite+pyrrhotite*

**(NiS+Pyr)-2:** *diaspore+serpentine+tremolite+aqueous+NiS+magnetite+pyrrhotite*

**NiS+Tro:** *diaspore+serpentine+talc+aqueous+NiS+magnetite+troilite*

## Phase regions on Figure S-4(b), C-poor aqueous fluid:

*1.diaspore+talc+aqueous+NiS+Magnetite+$CaCO_3$+Pyrrhotite*
*2. diaspore+talc+aqueous+$Mg_3(PO_4)_2$+NiS+Magnetite+$CaCO_3$+Pyrrhotite*
*3. diaspore+talc+aqueous+$CaSO_4$+NiS+Magnetite+$CaCO_3$+Pyrrhotite*
*4. diaspore+talc+aqueous+$CaSO_4$+NiS+Magnetite+$CaMg(CO_3)_2$+Pyrrhotite*
*5. diaspore+talc+aqueous+ $Mg_3(PO_4)_2$+$CaSO_4$+NiS+Magnetite+$CaMg(CO_3)_2$+Pyrrhotite*
*6. diaspore+talc+aqueous+ $Mg_3(PO_4)_2$+$CaSO_4$+NiS+Magnetite+ $CaCO_3$+Pyrrhotite*
*7. diaspore+talc+aqueous+ $CaSO_4$+NiS+ $CaMg(CO_3)_2$+hematite*
*8. diaspore+talc+aqueous+$Mg_3(PO_4)_2$+$CaSO_4$+NiS+ $CaMg(CO_3)_2$+hematite*
*9. diaspore+serpentine+talc+aqueous+$Mg_3(PO_4)_2$+$CaSO_4$+NiS+ $CaMg(CO_3)_2$+hematite*
*10. diaspore+serpentine+talc+aqueous+$CaSO_4$+$Fe_2NiO_4$+ $CaMg(CO_3)_2$+hematite*
*11. diaspore+serpentine+talc+aqueous+$CaSO_4$+NiS+$CaMg(CO_3)_2$+hematite*
*12. diaspore+serpentine+talc+aqueous+$CaSO_4$+NiS+$CaCO_3$+hematite*
*13. diaspore+serpentine+talc+aqueous+$CaSO_4$+$Fe_2NiO_4$+$CaCO_3$+hematite*
*14. diaspore+serpentine+talc+aqueous+$CaSO_4$+$Fe_2NiO_4$+$CaCO_3$+hematite+tremolite*
*15. diaspore+serpentine+talc+aqueous+$Fe_2NiO_4$+$CaCO_3$+hematite+tremolite*
*16. diaspore+serpentine+talc+aqueous+$Fe_2NiO_4$+hematite+tremolite*

### *Shaded area:*

**Dol+$Mg_3(PO_4)_2$+NiS+Pyr:** *diaspore+serpentine+talc+ $CaSO_4$+aqueous+ $Mg_3(PO_4)_2$ +NiS +magnetite+$CaCO_3$+Pyrrhotite*

**Cal+$Mg_3(PO_4)_2$+NiS+Pyr:**
*diaspore+serpentine+talc+aqueous+$Mg_3(PO_4)_2$+NiS+magnetite+$CaCO_3$+Pyrrhotite*

**Cal+NiS+Pyr:**

***(Cal+NiS+Pyr)-1**:*
*diaspore+serpentine+talc+$CaSO_4$+aqueous+NiS+magnetite+$CaCO_3$+Pyrrhotite*

***(Cal+NiS+Pyr)-2**: diaspore+serpentine+talc+aqueous+NiS+magnetite+$CaCO_3$+Pyrrhotite*

***(Cal+NiS+Pyr)-3:***
*diaspore+serpentine+talc+tremolite+aqueous+NiS+magnetite+$CaCO_3$+Pyrrhotite*

**NiS+Pyr:** *diaspore+serpentine+talc+tremolite+aqueous+NiS+magnetite+Pyrrhotite*

**NiS:** *diaspore+serpentine+talc+tremolite+aqueous+NiS+magnetite*

**(i):** *diaspore+serpentine+talc+tremolite+aqueous+magnetite+$Fe_2NiO_4$*

**Cal:** *diaspore+serpentine+talc+tremolite+aqueous+magnetite+$CaCO_3$+$Fe_2NiO_4$*

**Cal+NiS:**

***(Cal+NiS)-1:*** *diaspore+serpentine+talc+tremolite+aqueous+NiS+magnetite+$CaCO_3$*

***(Cal+NiS)-2:***
*diaspore+serpentine+ $CaSO_4$+talc+tremolite+aqueous+NiS+magnetite+$CaCO_3$*

***(Cal+NiS)-3:***
*diaspore+serpentine+ $CaSO_4$+talc+aqueous+NiS+magnetite+$CaCO_3$*

**Dol+NiS:**
*diaspore+serpentine+ $CaSO_4$+talc+ $CaMg(CO_3)_2$+aqueous+NiS+magnetite*

**Dol+NiS+Pyr:**
*diaspore+serpentine+ $CaSO_4$+talc+ $CaMg(CO_3)_2$+aqueous+NiS+magnetite+Pyrrhotite*